\documentclass[10pt,twocolumn]{article}

\usepackage[utf8]{inputenc}
\usepackage[T1]{fontenc}
\usepackage[a4paper,margin=1.8cm]{geometry}
\usepackage{graphicx}
\usepackage{amsmath,amssymb}
\usepackage{siunitx}
\usepackage{booktabs}
\usepackage{authblk}
\usepackage{titlesec}
\usepackage{abstract}
\usepackage{eurosym}
\usepackage{makecell}

\usepackage{booktabs}
\usepackage{tabularx}
\usepackage{array}

\usepackage{hyperref}
\hypersetup{
  colorlinks=true,
  linkcolor=blue,
  citecolor=blue,
  urlcolor=blue
}

\titleformat{\section}{\large\bfseries}{\thesection.}{0.5em}{}
\titleformat{\subsection}{\normalsize\bfseries}{\thesubsection.}{0.5em}{}

\newcolumntype{L}[1]{>{\raggedright\arraybackslash}p{#1}}
\newcolumntype{C}[1]{>{\centering\arraybackslash}p{#1}}

\begin{document}

\title{\bfseries On the Effect of Pixel Latency and Low-Pass Filtering in Event-Based Flow Visualization}
%\title{\bfseries On the Effect of Pixel Latency and Low-Pass Filtering on Event-Based Data for Flow Visualization}
%\title{\bfseries Experimental Observation of Pixel Latency in an Event-Based Camera for Flow Visualization}
%\title{\bfseries Experimental Observation of Local Saturation in an Event-Based Camera for Flow Visualization}
%\title{\bfseries Local event-based sensor saturation and equivalence frame-based event-based for flow visualization}
\author[1]{Nicolas Lanchon}
%\author[1]{et al.}
\author[1]{Adam Cheminet}
%\author[1]{Bérengère Dubrulle}
\affil[1]{Université Paris-Saclay, CEA, CNRS, SPEC, 91191 Gif-sur-Yvette, France}

\date{}

\twocolumn[
  \maketitle
  \begin{onecolabstract}
     In theory, when an event-based camera observes a statistically stationary flow seeded with particles, its event rate should increase proportionally with the characteristic flow velocity. In this Letter, we experimentally show that this relationship breaks down at high particle velocities, leading to a saturation of the event rate that we refer to as ``local saturation,'' well below the global sensor saturation level. We argue that the finite temporal response of individual pixels, including the effect of pixel latency, can act as a temporal low-pass filter on the incident light intensity and progressively reduce the temporal consistency of particle trajectories. We further investigate the influence of particle density and camera bias settings on local saturation and show that it is governed by the most restrictive of the camera's temporal limitations. In our baseline configuration, pixel latency appears to be dominant, whereas, under other settings, the low-pass filter controlled by camera bias or the refractory period can become the dominant limitation. Finally, we investigate the influence of particle size and laser optical power and show that increasing the available light extends the range of particle velocities before local saturation occurs. 
  \end{onecolabstract}
  \vspace{1em}
]

\section{Introduction}

Experimental flow visualization using event-based cameras is currently the subject of extensive research and development efforts. Developing generalizations of particle-tracking~\cite{Lanchon2026, Sachs2026, AlSattam2024} and PIV-like algorithms~\cite{Willert2022} that fully exploit the specific features of event-based cameras remains challenging. Several approaches have been proposed to address this challenge, using different strategies to exploit the temporal and asynchronous nature of event-based data (see a review in the introduction of~\cite{Lanchon2026}).

Beyond the development of dedicated processing algorithms, several challenges arise when applying event-based cameras to experimental flow visualization. In particular, event-based cameras provide several adjustable bias parameters that must be selected according to the experimental conditions. These include the contrast thresholds $b_{\mathrm{on}}$ and $b_{\mathrm{off}}$ for the generation of positive and negative events, respectively; the parameters $b_{\mathrm{fo}}$ and $b_{\mathrm{hpf}}$, which affect the temporal passband filtering of the light intensity signal at the pixel level; and the refractory period parameter $b_{\mathrm{refr}}$, which determines the minimum time interval between two successive events generated by the same pixel. Although these parameters are directly accessible to the user, their numerical values are not straightforwardly related to experimentally relevant quantities. Consequently, predicting the influence of camera settings on the recorded data and selecting appropriate parameters for a given flow visualization experiment remain challenging.

The behavior of several of these bias have been investigated by specialized groups. By placing a controlled blinking light source directly in front of the camera, previous studies have, for example, shown that the effective contrast threshold exhibits significant variability, reaching fluctuations of up to 10~\% of its nominal value~\cite{Lichtsteiner2008,McReynolds2022}. Regarding the temporal filtering properties of event-based cameras, these studies established that the low-pass response of the sensor, when control by $b_{\mathrm{fo}}$, can be approximately described by a causal first-order filter~\cite{McReynolds2022}. Moreover, its cutoff frequency depends on both the incident light intensity and the event contrast threshold, preventing an \textit{a priori} estimation of this quantity in a flow visualization experiment. Besides, to the best of our knowledge, no quantitative study has yet characterized the high-pass filter bias $b_{\mathrm{hpf}}$ proposed by the event-based cameras.

Beyond the properties directly controlled by the camera bias parameters, additional limitations may affect the use of event-based cameras for quantitative flow visualization. First, when the event generation rate becomes too high, the camera saturates because the bandwidth of the sensor is insufficient to transmit and record all generated events. This phenomenon, which we refer to as global saturation, causes the sensor arbiter to process events sequentially, effectively generating them ``line by line,'' which can lead to unrealistic event timestamps (see, e.g., Fig.~3 of Ref.~\cite{Willert2023}).

\begin{figure*}[ht]
    \centering
    \includegraphics[width=17cm]{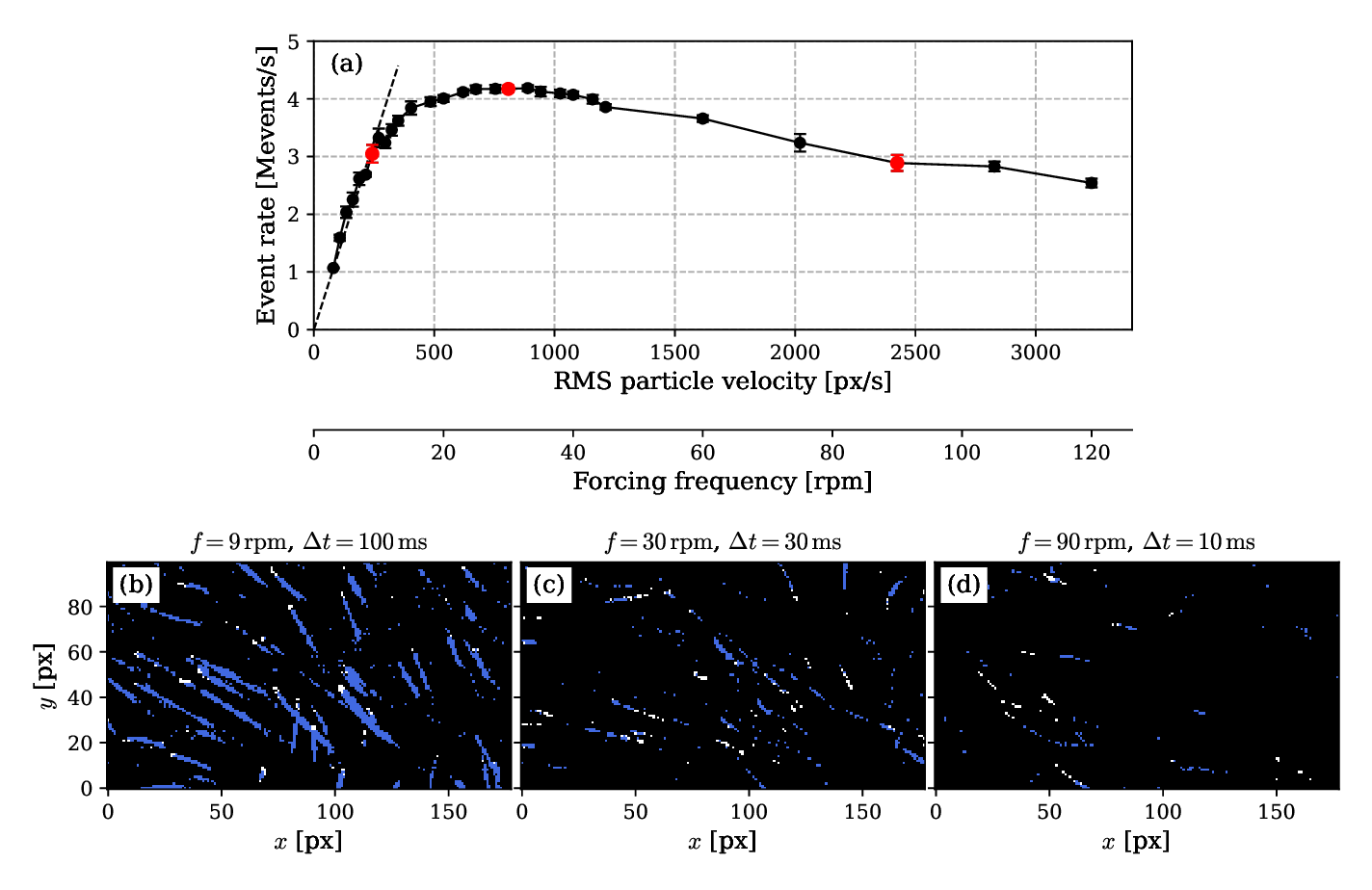}
    \caption{Panel~(a): event rate generated by the event-based camera when observing the flow for various forcing frequencies, or equivalently, various RMS particle velocities. The dotted line highlights the linear behavior at low particle velocities. The particle density is $0.002$~particle~per~pixel (ppp) and is kept constant for all run. Moreover, hereafter $1$~Mevents/s$= 10^6$~events/s. Panels~(b)--(d): typical appearance of the recorded data for three forcing frequencies~$f$, indicated in red in panel~(a). Pseudo-images are constructed by accumulating events over accumulation times~$\Delta t$ of $100$~ms, $30$~ms, and $10$~ms, respectively. Positive events are shown in white, while negative events are shown in royal blue. The pseudo-images shown here correspond to a $100$~px-high zoom of a larger field of view.}
    \label{fig:premiere}
\end{figure*}

Another important limitation is pixel latency, which corresponds to the characteristic response time of an event-based sensor to a light excitation. Pixel latency in the context of flow visualization has recently been investigated by Willert \textit{et al.}~\cite{Willert2023} using pulsed illumination. By comparing the timestamps of the generated events with the actual emission times of the light pulses, the authors showed that, in this context, pixel latency consists of both a systematic delay and an uncertainty in the event timestamps. Under continuous illumination, however, the consequences of pixel latency for flow visualization remain, until now, less clear.

In this Letter, we highlight another form of camera saturation that occurs locally at the pixel level. Unlike global saturation, which results from limitations of the sensor as a whole, this local saturation originates from limitations in the temporal response of individual pixels. We first fully characterize this local saturation experimentally for various forcing frequencies, particle densities, and camera bias settings. In practice, this local saturation can severely limit the performance of event-based cameras for flow visualization. We then show that this phenomenon can be understood as a consequence of temporal filtering of the incident light intensity, either through the low-pass filter controlled by the bias $b_{\mathrm{fo}}$ or through the intrinsic pixel latency (which can itself act as a low-pass filter), or even through the refractory period $b_{\mathrm{refr}}$. Finally, we discuss possible approaches to partially overcome local saturation.

\begin{figure*}[ht]
    \centering
    \includegraphics[width=15cm]{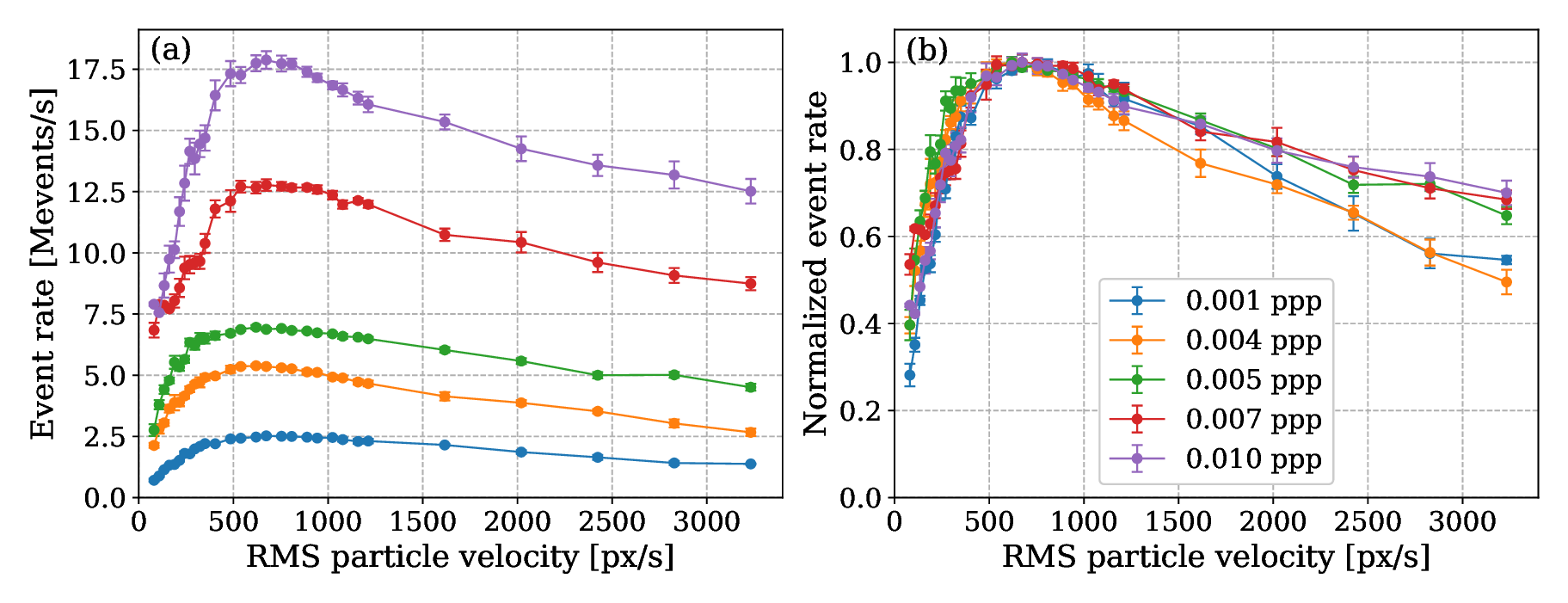}
    \caption{Event rate measured by the camera as a function of the RMS particle velocity for various particle densities. Particle density is expressed in \textit{particles per pixel} (ppp). Right: same data, with the event rate normalized by its maximum value for each particle density.}
    \label{fig:variousDensity}
\end{figure*}

\section{Experimental observation of local saturation}

The basic assumption underlying this study is that faster particle motion should generate a larger number of events per unit of time. Consequently, for a statistically stationary flow with a fixed particle density, the event rate recorded by the camera is expected to increase proportionally with a characteristic velocity of the flow. As we show throughout this Letter, however, this intuitive expectation is not satisfied in practice.

\subsection{Experimental set-up}

To investigate this behavior, we consider a classical flow generated by a von Kármán apparatus consisting of two counter-rotating impellers with curved blades of radius $R = 10$~cm, separated by a blade-to-blade distance of $14$~cm, and enclosed in a cylinder filled with water. The device used here was built approximately two decades ago, and the turbulent flow it generates has been extensively characterized in previous studies by members of our group (see, e.g., detailed descriptions in~\cite{Cortet2010,Saint-Michel2013}). In particular, previous studies have established the conversion between the forcing frequency and the \textit{Root-Mean-Square} (RMS) velocity in the middle plane of the flow. In the present work, we use the forcing frequency as a proxy for the characteristic particle velocity, which is sufficient for the scaling analysis presented here. In the configuration considered here, the impellers rotate in opposite directions in the scooping mode, corresponding to the so-called ``ANTI'' configuration~\cite{Dubrulle2019}. Various impeller rotation frequencies $f$ are investigated.

The camera used in this study is a Prophesee EVK4-HD event-based camera equipped with an IMX636 sensor with a resolution of $1280 \times 720$~px${}^2$ and a physical pixel size of $4.86$~µm. The camera observes a vertical field of view of $17.3 \times 9.7$~cm${}^2$ located in the mid-plane of the von Kármán cell, through an optical system with a focal length of $16$~mm. The optical axis is perpendicular to the observation plane. Illumination is provided by a continuous-wave diode laser (Laser Tree LT-40W-AA) with an optical power of $5$~W. The laser beam is shaped into a light sheet using a Powell lens with a fan angle of $15^\circ$. For most of the study, we use silver-coated hollow glass spheres supplied by Dantec, with an average diameter of $15$~µm and a density of $1.4$~g/cm$^3$. Other particle types and laser powers are investigated in Fig.~\ref{fig:variousParticle} and related discussion.

\subsection{Local saturation}

In Fig.~\ref{fig:premiere}, we plot the event rate recorded by the camera while observing the flow over a range of forcing frequencies (or equivalently over a range of RMS particle velocities). The event rate includes both positive and negative events. The event contrast thresholds are set to their maximum values to reduce noise, while the passband filtering and refractory parameters are kept at their default values.

First, we observe, as expected, that at low particle velocities, the event rate is proportional to the particle velocity. However, as the velocity increases, the event rate progressively deviates from this linear behavior and reaches a maximum of approximately $4$~Mevents/s. This maximum event rate is at least ten times lower than the global saturation level (e.g., $60$~Mevents/s in Ref.~\cite{Willert2023} with the same sensor). We refer to this phenomenon as \textit{local saturation} and define the \textit{critical particle velocity} as the velocity at which the event rate starts to significantly deviate from its linear behavior. In Fig.~\ref{fig:premiere}, the critical particle velocity is approximately $400$~px/s. Beyond this maximum, the event rate slightly decreases at higher velocities.

To better understand the effect of local saturation at the trajectory level, we show pseudo-images obtained at three forcing frequencies in Fig.~\ref{fig:premiere}, panels~(b)--(d), corresponding to the linear, saturated, and strongly saturated regimes, respectively. Positive and negative events are shown in white and royal blue, respectively. In the linear regime---at low particle velocities---particles appear as wide, clear, and well-defined trajectories. Positive events are largely covered by negative events, except at the leading edge of the trajectories. When the particle velocity exceeds the critical value, the trajectories become thinner and increasingly fragmented, and some positive events are no longer covered by negative events. At higher velocities, this effect becomes even more pronounced: when still distinguishable, the trajectories are thin and frequently fragmented. Large regions of the particle field become intermittently dark, with only isolated events remaining.

\begin{figure*}[ht]
    \centering
    \includegraphics[width=15.5cm]{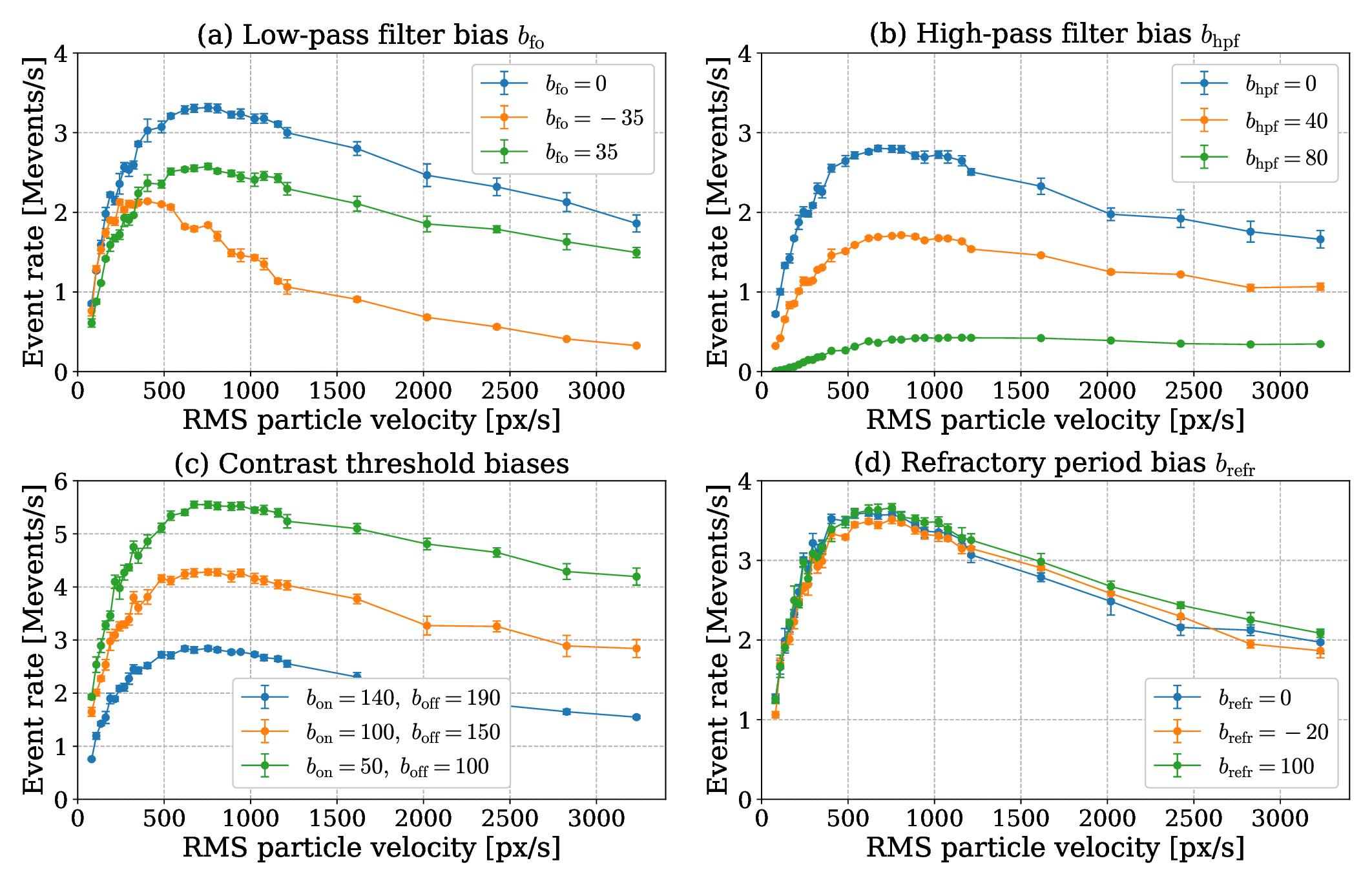}
    \caption{Event rate as a function of the RMS particle velocity for various camera bias settings. Bias parameters not varied in each panel are kept at the same values as in the baseline configuration used for the data shown in Fig.~\ref{fig:premiere}, shown here in blue here.}
    \label{fig:variousBias}
\end{figure*}

\subsection{Effect of various particle density}

To further investigate this effect, in Fig.~\ref{fig:variousDensity}, we reproduce the experiment for various particle densities, estimated to range from $0.001$~ppp to $0.010$~ppp. The particle density is estimated by counting clusters of events in reconstructed pseudo-images. We observe that the higher the particle density, the higher the event rate at saturation. Remarkably, however, the critical particle velocity remains the same for all tested particle densities. This behavior is further highlighted in the right panel of Fig.~\ref{fig:variousDensity}, where the event rate is normalized by its maximum value for each particle density. All curves collapse onto a single curve in the linear and saturated regimes, with differences appearing only at higher velocities. This kind of dependence of the saturation event rate on particle density provides strong evidence for the local nature of the saturation, in which pixels saturate independently of one another. In particular, since the critical particle velocity is independent of particle density, local saturation does not appear to limit the spatial resolution in PIV applications.

\subsection{Effect of camera settings}

To conclude the systematic study of local saturation, we explore in Fig.~\ref{fig:variousBias} the influence of the camera biases on the saturation behavior. Since the camera biases are normalized by the manufacturer, a quantitative evaluation of their influence on the saturation process is not possible. However, their qualitative influence can be investigated. For each panel of Fig.~\ref{fig:variousBias}, we test three values of the corresponding bias, while keeping all other parameters at the same configuration as in Fig.~\ref{fig:premiere}, hereafter referred to as the ``baseline'' configuration. In this configuration, the thresholds are set to their maximum values, while the other biases are kept at their default values.

\begin{itemize}
\item \textit{Low-pass filter} --- In panel~(a), we vary the bias associated with the low-pass filter. Decreasing this bias results in a significant decrease in both the critical particle velocity and the event rate, whereas increasing the bias compared with the baseline does not affect the critical particle velocity but leads to a decrease in the event rate. These observations suggest that the event rate reaches a maximum at an intermediate value of the bias $b_{\mathrm{fo}}$, while the critical particle velocity reaches a plateau.

%This observation is consistent with the interpretation that saturation originates from a low-pass filtering effect at the pixel level. Decreasing this bias reduces the cutoff frequency of the filter, making it more restrictive. \cor{Surprisingly, increasing this parameter does not significantly affect the critical particle velocity and even results in a lower event rate, although the corresponding increase in cutoff frequency should make the filter more permissive. The origin of this behavior remains unclear.}

\item \textit{High-pass filter} --- In panel~(b), we vary the bias associated with the high-pass filter. As this bias is increased, the event rate decreases, consistent with an increase in the cutoff frequency of the high-pass filter. Interestingly, the critical particle velocity also exhibits a small increase with this bias, from approximately $400$~px/s to $700$~px/s over the range of tested values.

\item \textit{Threshold} --- In panel~(c), we vary the event contrast threshold by decreasing both the positive and negative thresholds. As expected, lowering these thresholds results in a higher event rate. No significant dependence of the critical particle velocity is observed. Moreover, the three curves collapse onto a similar curve when the event rate is normalized by its maximum value.

\item \textit{Refractory period} --- As shown in panel~(d), our data are not affected by the bias controlling the refractory period. In our experimental configuration, the refractory period is most likely too short compared with the pixel latency or low-pass cutoff $b_{\mathrm{fo}}$ to any play significant role.
\end{itemize}

\section{Discussion}

In light of these observations, local saturation appears to impose a significant limitation on the maximum particle velocity that can be reliably measured using event-based cameras. The independence of the critical particle velocity from particle density suggests that local saturation occurs independently at the pixel level, rather than at the level of the sensor as a whole, and is associated with the passage of a single particle, rather than with the repeated passage of particles over the same pixel. Furthermore, since high velocities are affected while low velocities remain unchanged, local saturation appears to result from the effects of low-pass filtering.

\begin{figure}[h!]
    \centering
    \includegraphics[width=8cm]{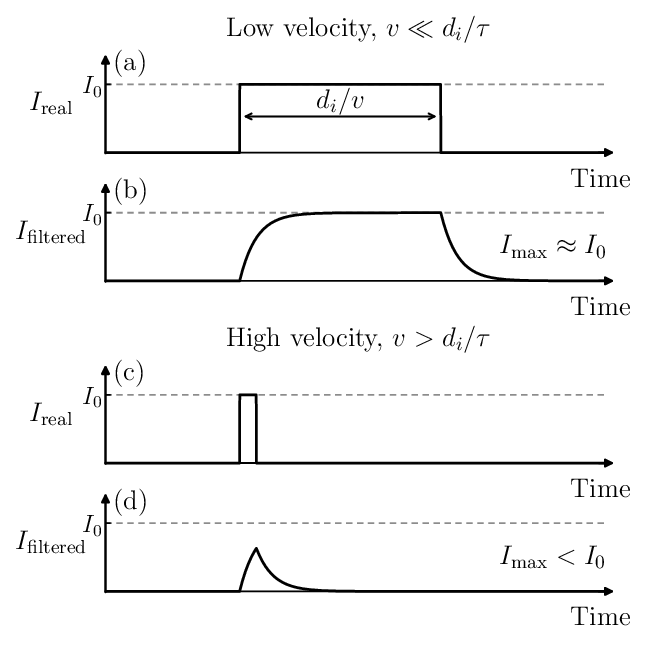}
    \caption{Schematic illustration of the effect of first-order low-pass filtering on the temporal light intensity profile of a pixel as a particle passes across it. (a,c) Unfiltered intensity profiles, $I_{\mathrm{real}}$, for low and high particle velocities, respectively. The pulse duration is $d_i/v$, where $d_i$ is the particle's image width and $v$ its velocity. (b,d) Corresponding filtered intensity profiles, $I_{\mathrm{filtered}}$, obtained using a first-order low-pass filter with time constant $\tau$. At low velocities ($v \ll d_i/\tau$), the maximum intensity remains approximately equal to $I_0$, whereas at high velocities ($v \gg d_i/\tau$), the peak intensity decreases significantly, resulting in fewer events being generated.}
    \label{fig:schema_effet_low_pass}
\end{figure}

To understand the effect of low-pass filtering of the light intensity on event-based data, let us consider a simple example. A particle moving at a constant velocity $v$ is imaged onto the sensor, producing a uniform light intensity profile over an image width $d_i$. The temporal light intensity profile $I_{\mathrm{real}}$ received by a single pixel is then a rectangular pulse of duration $d_i/v$. Let us assume that the light intensity is filtered before the event generation process by a first-order low-pass filter characterized by a time constant $\tau$:
\begin{equation}
    \tau \frac{\mathrm{d} I_{\mathrm{filtered}}}{\mathrm{d}t} + I_{\mathrm{filtered}} = I_{\mathrm{real}} \, .
\end{equation}
As illustrated in Fig.~\ref{fig:schema_effet_low_pass}, the filtered intensity profile consists of two exponential segments which smooth the original rectangular pulse. An important consequence for event generation is that, at low velocities ($v \ll d_i/\tau$), the maximum light intensity remains approximately unchanged by filtering, such that $I_{\max} \approx I_0$. In contrast, at high velocities ($v \gg d_i/\tau$), the maximum intensity decreases significantly, with $I_{\max} < I_0$.

The number of events generated by a pixel during the passage of a particle depends on the logarithmic intensity variation, $\log(I_{\max}/I_{\min})$, relative to the event threshold. Below the critical velocity, the maximum intensity remains approximately constant, and the number of events generated by each pixel is therefore expected to remain largely unchanged. Above this velocity, however, the decreasing peak intensity leads to a progressively smaller number of events, until the intensity variation becomes insufficient to trigger any events. The resulting loss of events can explain the apparent fragmentation of particle trajectories as the critical velocity is approached. This effect is further amplified by the substantial variability of event thresholds, which has been reported to be of the order of $10\%$ of their nominal value in current event-based cameras~\cite{McReynolds2022}.

In event-based cameras, three different mechanisms can act as low-pass filters and lead to local saturation. The first is the low-pass filter controlled by the bias $b_\mathrm{fo}$, which can be described as a causal first-order filter~\cite{McReynolds2022}. The strong dependence of the critical particle velocity on $b_\mathrm{fo}$ observed at low values of this bias in Fig.~\ref{fig:variousBias}(a) suggests that this filter is responsible for the observed saturation in this regime. However, as $b_\mathrm{fo}$ increases, thereby increasing the corresponding cutoff frequency, the critical particle velocity becomes independent of this bias. This suggests that another mechanism becomes dominant at higher values of $b_\mathrm{fo}$. A likely candidate is pixel latency, which reflects the finite temporal response of a pixel to an excitation and can therefore act as an effective low-pass filter on the incident light intensity. It is worth emphasizing that pixel latency is more complex than a simple time shift; rather, it should be interpreted as a characteristic response time of the sensor's electronic circuitry. The local saturation observed in the baseline configuration in Fig.~\ref{fig:premiere} is therefore likely dominated by pixel latency. Finally, the refractory period can also be viewed as an additional low-pass filter that may contribute to local saturation when its associated timescale becomes sufficiently large. However, no such regime is observed in the present experiments. More generally, the mechanism controlling local saturation is expected to be the most restrictive temporal limitation, corresponding to the lowest effective cutoff frequency among these different low-pass filtering.

Importantly, the degradation of the raw data induced by low-pass filtering is progressive rather than abrupt. When the particle velocity is only moderately above the critical velocity, particle trajectories remain distinguishable, although their quality is progressively degraded. The resulting data are therefore not necessarily unusable, but their quality is no longer optimal and they become increasingly less suitable for quantitative processing as the particle velocity moves further into the saturated regime.

\section{Possible (partial) solutions}

\begin{figure}
    \centering
    \includegraphics[width=8cm]{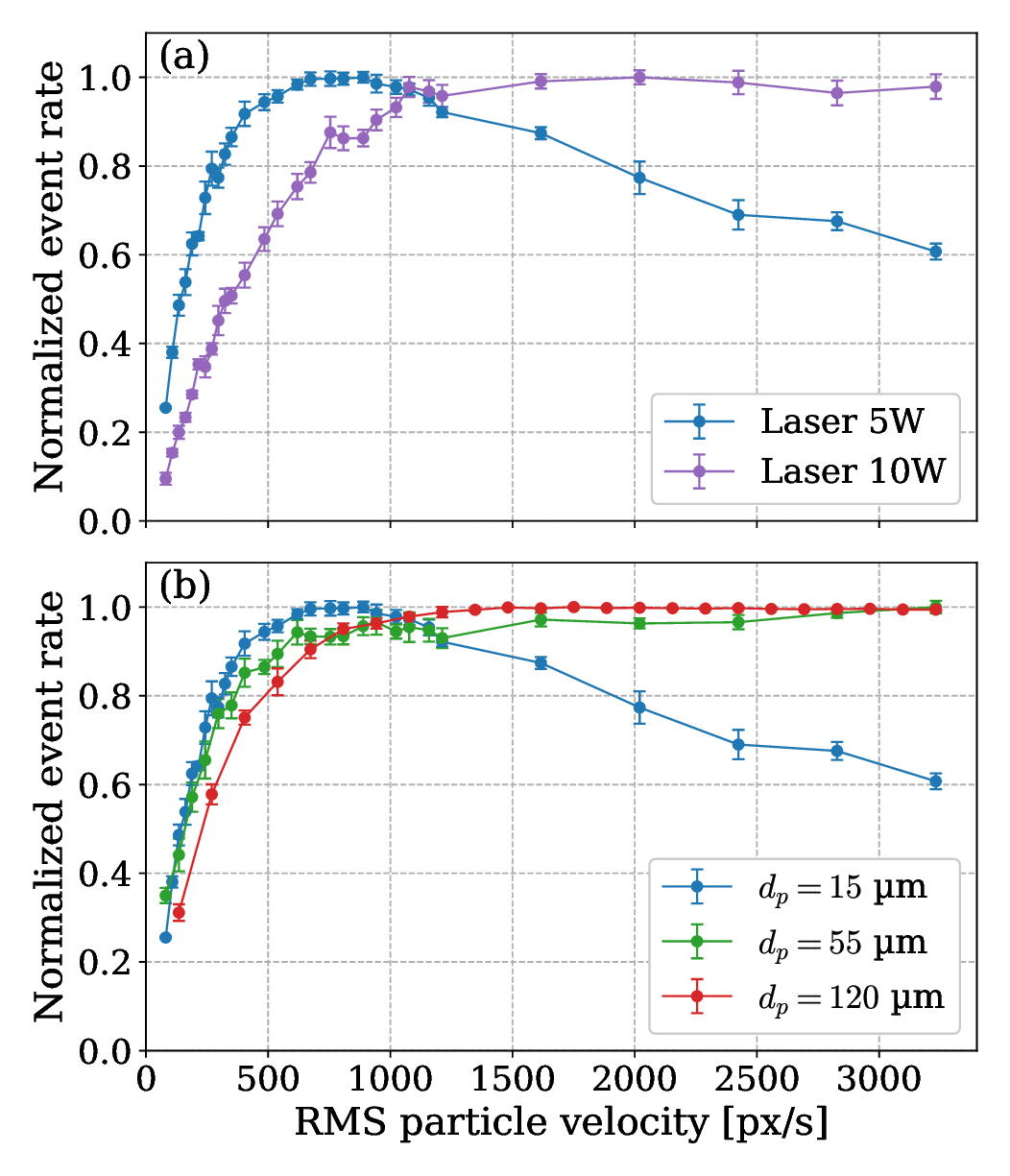}
    \caption{Event rate normalized by its maximum value as a function of the RMS particle velocity for different laser powers and particle types. Particles are identified by their diameter and lasers by their optical power; see the text for their detailed characteristics. Data shown in blue are the same as those presented in Fig.~\ref{fig:premiere}.}
    \label{fig:variousParticle}
\end{figure}

To conclude this study, we investigate possible approaches to increase the critical particle velocity associated with local saturation when driven by pixel latency. During our experiments, we tested three types of particles and two illumination powers. The particles were: silver-coated hollow glass spheres supplied by Dantec, with an average diameter of $15$~µm and a density of $1.4$~g/cm$^3$ (used throughout the rest of the study); white Vestosint particles supplied by LaVision, with a diameter of $55$~µm and a density of $1.2$~g/cm$^3$; and copolyamide particles supplied by TecFlow, with an average diameter of $120$~µm and a density of $1.05$~g/cm$^3$. Regarding the illumination, we tested two continuous-wave diode lasers: a Laser Tree LT-40W-AA 12V with an optical power of $5$~W (used throughout the rest of the study), and a Laser Tree LT-80W-AA-Pro 24V with an optical power of $10$~W. The different particle types were tested using the $5$~W laser, while the two laser powers were compared using the $15$~µm particles.

The results of these comparisons are shown in Fig.~\ref{fig:variousParticle}. We observe that the critical particle velocity increases progressively with both particle size and illumination power. For the $120$~µm particles, the critical particle velocity increases up to approximately $500$~px/s, while using the $10$~W laser leads to critical velocities reaching approximately $800$~px/s. In addition, the slow decrease of the event rate observed at high velocities for the reference configuration is no longer apparent for the other particle types and illumination conditions.

The effect of particle size can most likely be understood in terms of the amount of light scattered by the particles. Indeed, increasing the particle diameter increases the amount of light reaching the pixels, similarly to increasing the laser power. In addition, since the pixel latency decreases with increasing light intensity~\cite{Lichtsteiner2008}, increasing the illumination is expected to extend the range of particle velocities over which the pixel can generate events without being affected by local saturation. Similarly, since the cutoff frequency of the low-pass filter controlled by $b_{\mathrm{fo}}$ is expected to increase with light intensity~\cite{McReynolds2022}, a similar increase in the critical particle velocity is expected when local saturation is driven by $b_{\mathrm{fo}}$.

From a practical perspective, local saturation provides an answer to the question of whether the illumination is sufficient for flow visualization with an event-based camera. For frame-based imaging, the criterion is relatively straightforward: the illumination is sufficient if the particles are clearly visible in the recorded images. For event-based imaging, the situation is more subtle because of the binary nature of the measurement. Particle trajectories may remain visible even when the quality of the data is no longer optimal. Users aiming to perform quantitative flow visualization with event-based cameras should verify that the operating conditions remain within, or sufficiently close to, the linear regime by performing a calibration measurement such as that presented in Fig.~\ref{fig:premiere}. %From this perspective, the presence of local saturation of the event rate can also be interpreted as an insufficient illumination level.

\section{Conclusion}

In conclusion, we have investigated the phenomenon of local saturation in an event-based camera while observing a turbulent flow seeded with tracer particles. We characterized this limitation by studying the relationship between the forcing frequency, used here as a proxy for the characteristic particle velocity, and the event rate. We observe that the expected linear relationship between these two quantities progressively breaks down above a critical particle velocity, beyond which the event rate starts to saturate. We investigated this phenomenon for various particle densities and camera bias settings.  We then discussed the origin of local saturation in terms of different temporal filtering mechanisms, including the bias-controlled low-pass filter and pixel latency. Finally, we showed that modifying the light intensity, either by varying the laser power or the particle diameter, can increase the critical particle velocity.

Considering local saturation driven by pixel latency as the main limiting factor for the observation of fast-moving particles also provides a criterion for estimating an equivalent maximum frame rate for the complete experimental system, including the camera, illumination, particles, and bias settings. In Fig.~\ref{fig:premiere}, we measure a critical particle velocity of approximately $400$~px/s. Assuming that a frame-based system is operated such that the typical particle displacement between two consecutive frames is $1$~px, our experimental configuration would therefore be equivalent, from a particle-tracking perspective, to a frame-based system able to operate at a maximum frame rate of approximately $400$~Hz. However, some event-based algorithms, used e.g. to compute Eulerian velocity fields, estimate the velocity within temporal interrogation windows, require particle displacements of several pixels between successive velocity measurements. In this case, the corresponding maximum equivalent acquisition frequency is reduced and can be estimated to up to $100$~Hz.

Local saturation, following from pixel latency, appears to be a major limitation for the use of event-based cameras for flow visualization at high Reynolds numbers. Even when the recorded data appear, at first glance, to be of acceptable quality, experimenters should remain attentive to the onset of local saturation to ensure that the raw data retain sufficient quality for subsequent quantitative processing. These observations highlight the need for event-based cameras with improved temporal response, reduced pixel latency, and higher pixel-level bandwidth. We hope that future generations of sensors will progressively alleviate this limitation and further extend the range of particle velocities accessible to event-based flow visualization.

\section*{Acknowledgments}

This work was supported by a French government grant managed by the Agence Nationale de la Recherche France 2030 under Reference No. ANR-24-RRII-0001. The authors would like to thank the ALEAS collaboration, particularly Bérengère Dubrulle and Nicolas Plihon, for their proofreading and valuable comments. The authors are also grateful to Cécile Wiertel-Gasquet, Vincent Padilla, Frédéric Coneggo, and the entire technical team of the SPEC laboratory for their experimental support.

\section*{Code availability}

The code and the datasets used for the analysis are available from the corresponding author upon reasonable request.

\end{document}